\documentclass[11pt,letterpaper]{article}
\usepackage[margin=1in]{geometry}
\usepackage[T1]{fontenc}
\usepackage{lmodern}
\usepackage{amsmath,amssymb,amsthm}
\usepackage{microtype}
\usepackage{setspace}
\usepackage{graphicx,placeins,needspace}
\usepackage[round,authoryear]{natbib}
\usepackage[hidelinks]{hyperref}
\makeatletter
\providecommand{\@LN}[2]{}
\makeatother
\newtheorem{theorem}{Theorem}
\newtheorem{proposition}{Proposition}
\theoremstyle{definition}
\newtheorem{condition}{Condition}
\newenvironment{keywords}
  {\begin{quote}\small\noindent\textbf{Keywords}\quad\ignorespaces}
  {\end{quote}}

\newcommand{\Hk}{\mathcal H_k}
\newcommand{\Fk}{\mathcal F_k}
\newcommand{\calX}{\mathcal X}

\newcommand{\tr}{\operatorname{tr}}

\hypersetup{pdftitle={Neyman-Orthogonal Kernel Tests for Equality of Regression Functions with Implications for Causal Inference},pdfauthor={Ao Sun and Paromita Dubey}}

\newcommand{\supplementlabel}[2]{\newlabel{supp-#1}{{#2}{}{Supplementary material}{supplement}{}}}
\supplementlabel{app:nuisance_rate_verification}{S2.7}
\supplementlabel{app:proofs_framework}{S1}
\supplementlabel{app:proofs_power}{S3}
\supplementlabel{app:crossfit}{S4}
\supplementlabel{app:numerical}{S5}
\supplementlabel{app:casino_details}{S6}
\supplementlabel{app:c0_universality}{S1.2}
\supplementlabel{app:proof_population_identification}{S1.1}
\supplementlabel{app:proofs_null}{S2}
\supplementlabel{lem:gaussian_norm}{S3}
\supplementlabel{app:proof_finite_sample_null_control}{S2.2}
\supplementlabel{prop:general_nord_asymptotic_validity}{S2}
\supplementlabel{con:full_sample_nuisance_rate}{S2}
\supplementlabel{eq:nuisance_vc_entropy}{S10}
\supplementlabel{prop:bounded_complexity_full_sample}{S4}
\supplementlabel{app:nord_condition_interpretation}{S2.5}
\supplementlabel{thm:explicit_finite_sample_null_rate}{S1}
\supplementlabel{eq:lasso_calibration_terms}{S29}
\supplementlabel{prop:lasso_growing_dictionary_validity}{S3}
\supplementlabel{prop:forest_logistic_validity}{S5}
\supplementlabel{lem:logistic_lasso_propensity_bound}{S13}
\supplementlabel{eq:learner_empirical_compatibility}{S62}
\supplementlabel{app:proof_dnn_nuisance_bound}{S2.9.7}
\supplementlabel{prop:dnn_full_sample_validity}{S6}
\supplementlabel{lem:gaussian_trace_tail}{S15}
\supplementlabel{app:proof_finite_power}{S3.1}
\supplementlabel{app:proof_gaussian_rate}{S3.2}
\supplementlabel{app:simulation_design}{S5.1}
\supplementlabel{app:pcm_comparison}{S5.2}
\supplementlabel{fig:simulation_size}{S4}
\supplementlabel{fig:simulation_additive}{S5}
\supplementlabel{fig:simulation_composition}{S7}
\supplementlabel{app:crossfit_stress}{S4.4}
\supplementlabel{app:crossfit_small_sample}{S4.5}
\supplementlabel{app:simulation_cate}{S5.3}
\supplementlabel{app:simulation_late}{S5.4}
\supplementlabel{tab:simulation_cate_size}{S1}
\supplementlabel{tab:simulation_late_size}{S2}
\supplementlabel{fig:casino_max_comparisons}{S9}
\supplementlabel{app:casino_full}{S6.2}
\supplementlabel{app:casino_covariates}{S6.1}
\supplementlabel{fig:real_data_casino_words}{S10}

\title{Neyman-Orthogonal Kernel Tests for Equality of Regression~Functions with Implications for Causal Inference}
\author{
  Ao Sun \qquad Paromita Dubey\\[0.6em]
  \small Department of Data Sciences and Operations, University of Southern California,\\
  \small 3670 Trousdale Parkway, Los Angeles, California 90089, U.S.A.\\[0.25em]
  \small \href{mailto:ao.sun@marshall.usc.edu}{\texttt{ao.sun@marshall.usc.edu}}
  \quad \href{mailto:paromita@marshall.usc.edu}{\texttt{paromita@marshall.usc.edu}}
}
\date{}

\begin{document}
\maketitle

\begin{abstract}
We study testing equality of regression functions across two populations with different covariate distributions, where the regression functions are estimated by flexible machine learning. We construct \emph{pseudo-residuals} by multiplying residuals from the pooled outcome and population-indicator regressions. Under strict overlap, their conditional mean identifies the regression contrast, while Neyman orthogonality removes first-order population bias from nuisance estimation. We embed this conditional mean in a reproducing kernel Hilbert space to define the Neyman-orthogonal regression discrepancy, and calibrate the test using a Gaussian multiplier bootstrap. We establish a finite-sample calibration bound separating oracle Gaussian approximation, nuisance estimation and covariance estimation errors. Our result gives conditions for valid and powerful inference without sample splitting. In a fixed Gaussian regression model, our test attains the minimax separation rate given by the inverse square root of the sample size. Under suitable assumptions, the test covers tests of zero conditional average treatment effects, zero conditional local average treatment effects, and zero conditional treatment effects in sharp regression discontinuity designs, without estimating these effect functions. Numerical studies examine size and power and illustrate gains over competing methods. We apply the test to negotiation dialogues to assess whether the relationship between participant satisfaction and opening-language covariates differs across environments.
\end{abstract}

\section{Introduction}
\label{sec:intro}

Comparing regression functions arises naturally in data integration, transfer learning, assessment of model stability, and causal inference \citep{frolich2007nonparametric,cattaneo2022regression,li2023efficient,ma2023optimally,dukes2026nonparametric}. In these problems, the populations often differ in their covariate distributions, there are several predictors, and the regression functions are commonly estimated using flexible machine-learning methods \citep{nie2021quasi,chernozhukov2025generic}. However, valid inference based on these estimates is challenging, especially when sample sizes are moderate. Calibration must account for the estimation errors, and using the same observations for estimation and testing introduces additional dependence. Sample splitting separates these tasks, but it reduces the observations available for each, which lowers power. This motivates tests for comparing regression functions that accommodate flexible learners while using the full sample for both estimation and testing.

In this paper, we develop the \emph{Neyman-orthogonal regression discrepancy} (NORD) for testing equality of regression functions. We formulate the null hypothesis as a restriction on the conditional mean of the \emph{pseudo-residuals}, defined as the product of the pooled outcome regression residuals and the population-membership residuals. When the population-membership propensity lies strictly between zero and one, this restriction characterizes equality of the regression functions. We then aggregate the resulting conditional moment restriction in a reproducing kernel Hilbert space (RKHS) to construct NORD. With a sufficiently rich kernel, NORD is zero if and only if the regression functions agree almost surely. This holds even when the two populations differ in their covariate distributions, conditional response variances, and error distributions.

A key feature of NORD is its Neyman-orthogonal construction \citep{robinson1988root,chernozhukov2018double}. Specifically, NORD is the supremum, over functions in the unit ball of a suitable RKHS, of the absolute values of Neyman-orthogonal moments, each given by the expectation of the product of the pseudo-residual and such a function. These moments eliminate the first-order population bias that arises from estimating the pooled outcome regression and the propensity. The remainder depends on the product of their estimation errors, which allows weaker rate requirements for each nuisance estimator. To establish valid inference without sample splitting, we control the dependence introduced by using the same observations for nuisance fitting and testing. We calibrate the resulting RKHS-based test statistic using a centered Gaussian multiplier bootstrap. We use the full sample for both tasks because, in moderate sample sizes, this improves estimation accuracy and testing power, as our numerical experiments illustrate. Our main contributions are as follows.

\begin{enumerate}
    \item[(a)] We propose a test for equality of regression functions based on NORD. The pooled outcome regression and the population-membership propensity, which serve as nuisance functions when targeting the regression contrast, can be estimated using flexible machine-learning methods. The reproducing property of the RKHS gives a closed-form representation of the test statistic. We establish conditions for valid inference by controlling the errors that nuisance estimation introduces into the test statistic and the bootstrap calibration. In our analysis, these conditions are not tied to a particular regression or classification learner.

    \item[(b)] We establish explicit conditions for valid inference when the same observations are used for nuisance estimation and testing. Neyman orthogonality makes the bias second-order in the nuisance estimation errors \citep{chernozhukov2018double}, and our analysis additionally controls the dependence introduced by sample reuse. 
One sufficient condition combines nuisance prediction rates with a localized complexity bound.
We consider fitting the propensity by logistic Lasso \citep{vandegeer2008highdimensional}
and illustrate how this condition can be verified for pooled outcome regression learners such as
linear Lasso \citep{tibshirani1996regression}, a subsampled CART forest
\citep{chi2022asymptotic}, and a ReLU network \citep{bhattacharya2024interaction}.
Under the null and standard regularity conditions for each of these learners, we show that both
the $\sqrt n$-scaled RKHS norm of the empirical mean score error and the empirical variance
of the score errors converge to zero in probability.
The conditions, detailed in Supplementary Section~\ref{supp-app:nuisance_rate_verification}, allow the number $p$ of candidate
outcome covariates to diverge at rates that depend on the outcome learner. For settings in which these full-sample conditions are difficult to verify, we also develop a cross-fitted alternative, CF-NORD. For a fixed number of folds, we establish its validity under held-out prediction and product-rate conditions, together with suitable moment assumptions, without requiring localized complexity restrictions on the fitted function classes.

    \item[(c)] We establish non-asymptotic calibration and power guarantees for the proposed test. Our calibration bounds separate oracle Gaussian approximation error, nuisance estimation error in the fitted RKHS score mean, and multiplier covariance estimation error. These bounds accommodate infinite-rank kernels through spectral properties of the covariance operator. They also hold for any fixed number of multiplier replications, explicitly accounting for the resulting discrete $p$-values. Our power bounds characterize the signal strength required for detection in terms of the population NORD, sampling variation, and nuisance estimation error. In a fixed Gaussian regression model, we establish matching minimax lower and upper bounds on the separation rate $n^{-1/2}$ in NORD, and show that the proposed test attains this rate when the intercept nuisance functions are estimated.

    \item[(d)] We show that, under suitable assumptions, NORD provides tests of causal null hypotheses without estimating the causal effects directly. Under conditional ignorability, equality of regression functions across treatment groups is equivalent to a zero conditional average treatment effect (CATE). For conditional local average treatment effects (LATEs) with a binary instrument, we show that NORD applies with the instrument as the population indicator, requiring only the pooled outcome regression and the instrument propensity---neither the first-stage function nor a ratio of conditional mean differences needs to be estimated. For sharp regression discontinuity designs under local randomization within a prespecified window around the cutoff, NORD applies with the assignment indicator as the population indicator and tests whether the conditional treatment effect within the window is zero. In each case, the calibration and power guarantees of NORD and CF-NORD carry over, provided the corresponding moment, nuisance and calibration conditions hold for the resulting scores.
\end{enumerate}

We examine the procedure through simulations that use additive splines, random forests, Lasso, and deep neural networks for the outcome regression. We compare empirical size and power with a single training--testing split and with existing tests. In the reported comparisons, NORD generally achieves higher empirical power than a single split. In supplementary experiments, we also examine CF-NORD and a setting in which sample reuse causes NORD to fail, which cross-fitting avoids. In a real data application on negotiation dialogues, we illustrate the comparison of conditional mean responses across environments using numerical and text-derived covariates.

\subsection{Related literature}
\label{subsec:intro_related_literature}

Tests for comparing regression curves range from parametric coefficient comparisons \citep{chow1960tests} to nonparametric bootstrap, integrated-distance, and residual empirical-process tests \citep{hall1990bootstrap,munk1998nonparametric,neumeyer2003nonparametric,pardo2007testing}, with extensions to unequal covariate distributions \citep{lavergne2001equality} and to characteristic functions of fitted residuals \citep{pardo2015anova}. Kernel permutation tests achieve finite-sample level control, but only under a known common covariate distribution and conditional error law \citep{fromont2012kernels} or under specified Gaussian regression and kernel conditions \citep{li2023partialpermutation}. These procedures thus rely on parametric models, on smoothing estimators that deteriorate with the number of predictors, or on restrictions shared across populations. NORD instead accommodates machine-learning estimators and allows the populations to differ in covariate distributions, conditional variances, and error distributions.

Under overlap, regression equality is equivalent to conditional mean independence of the response and the population indicator given the covariates, which connects our problem to covariate significance testing. Classical significance tests rely on smoothing and the bootstrap \citep{delgado2001significance,lavergne2015significance}, while recent machine-learning approaches include the projected covariance measure (PCM) of \citet{lundborg2024projected}, the partial mean independence test of \citet{cai2025partialmean}, and contrasts in oracle predictive performance \citep{williamson2023general}. These procedures learn a projection direction or compare predictive risks, and they rely on sample splitting to control the type-I error. NORD requires neither---aggregating Neyman-orthogonal residual moments over the unit ball of an RKHS gives an omnibus test without a learned direction, using every observation for both nuisance fitting and testing.

The kernel construction builds on RKHS discrepancies for two-sample and independence testing \citep{gretton2007independence,gretton2012kernel} and on kernel conditional moment tests, which express a conditional restriction through a family of unconditional moments \citep{muandet2020kernel}. Related kernel tests target learned functions, including regression equality \citep{luedtke2019omnibus}, and restricted-score and orthogonal-kernel methods correct for estimated nuisance parameters while permitting full-sample estimation under empirical-process conditions \citep{sancetta2022testing,escanciano2024gaussian}. Closest to our work, \citet{escanciano2024gaussian} develops Neyman-orthogonal kernel tests for conditional moment models using a projected kernel with parametric nuisance models and provides asymptotic guarantees. In NORD, orthogonality is intrinsic to the residual product and holds for both nonparametric nuisance functions, so the kernel needs no projection and treatment effects are tested without a parametric propensity model. Our theory is also non-asymptotic and specific to regression equality, with calibration bounds that separate the sources of error, finite-sample power guarantees, a matching minimax benchmark, and full-sample conditions based on localized complexity bounds.

The residual product, the key ingredient of NORD, also underlies the generalized covariance measure (GCM) of \citet{shah2020hardness}, its weighted extensions with covariate-dependent directions \citep{scheidegger2022weighted}, and its Hilbert-space extensions, which permit full-sample nuisance fitting under in-sample prediction conditions \citep{lundborg2022hilbert}.
\citet{fernandez2024general} use the orthogonalized residual product to test
conditional independence, while NORD uses it to test equality of conditional
means across populations. For example, two populations with equal conditional
means and different conditional variances satisfy the null hypothesis underlying NORD and violate
the null hypothesis conditional independence. In this setting, interpreting a rejection
as evidence of unequal conditional means would be a false positive.
%When the two methods use the same kernel and the same fitted residuals for the response and the binary population indicator, the kernelized GCM coincideswith the squared NORD sample statistic. 
Extending calibration from the null hypothesis of conditional independence to the broader
null hypothesis of equal conditional means requires a separate argument.

A recent work which is close to our aim is \citet{yan2025machine}, who compare regression functions using machine-learning fits evaluated in the opposite population and paired kernel statistics. NORD instead fits a pooled outcome regression and a population propensity on all observations, so no regression function is extrapolated to the other population's covariates, and its statistic uses all observation pairs rather than a fixed pairing. Its Neyman-orthogonal residual product also keeps nuisance estimation errors second-order under both the null and the alternative, whereas first-order errors enter their analysis under the alternative.

In summary, NORD combines three properties that existing methods provide only in part--- it tests the conditional-mean null while allowing the populations to differ in covariate distributions, conditional variances, and error distributions; it remains valid with flexible nuisance estimators fitted and evaluated on the same observations; and it comes with non-asymptotic calibration and power guarantees. These guarantees extend to tests of zero conditional average treatment effects, conditional local average treatment effects, and sharp regression discontinuity effects.

The remainder of the paper is organized as follows. Section~\ref{sec:experiment} introduces NORD, the test statistic and the multiplier bootstrap, and establishes the connection to causal inference. Section~\ref{sec:null_theory} develops the finite-sample calibration theory, including the conditions for full-sample nuisance fitting and their verification for specific learners. Section~\ref{sec:power_limits} establishes finite-sample power guarantees and the minimax separation rate. Sections~\ref{sec:numerical_studies} and~\ref{sec:real_data} present the numerical studies and the negotiation application, and Section~\ref{sec:discussion} concludes. The supplement contains all proofs (Sections~\ref{supp-app:proofs_framework}--\ref{supp-app:proofs_power}), the cross-fitted procedure CF-NORD (Section~\ref{supp-app:crossfit}), additional numerical results (Section~\ref{supp-app:numerical}), and further details on the application (Section~\ref{supp-app:casino_details}).

\section{Testing Regression Equality via Orthogonal Kernel Moments}
\label{sec:experiment}

We observe independent copies $W_i=(X_i,D_i,Y_i)$, $i=1,\ldots,n$, of
$W=(X,D,Y)\sim P$ on $\mathcal W=\calX\times\{0,1\}\times\mathbb R$,
where $\calX$ is a standard Borel space. This includes Euclidean
covariate spaces and, more generally, complete separable metric spaces
with their Borel $\sigma$-fields. The indicator
$D$ records population membership, and $P_X$ is the pooled covariate law.
Assume $E_PY^2<\infty$ and define
{$m_d(x)=E_P(Y\mid X=x,D=d)$, $d=0,1$, and
$e_0(x)=P(D=1\mid X=x)$,}
where $m_d$ is the conditional mean response in population $d$,
and the propensity $e_0$ is the conditional probability of membership
in population $1$ given $X=x$. Our goal is to test
\begin{equation}
\label{eq:null_original}
 H_0:m_1=m_0\quad P_X\text{-almost surely},
 \qquad H_1:P_X(m_1\ne m_0)>0.
\end{equation}
To this end, we impose Condition~\ref{con:integrability_overlap},
which ensures that both populations are represented at
$P_X$-almost every covariate value. 

\begin{condition}[Strict overlap]
\label{con:integrability_overlap}
$0<e_0(X)<1$ almost surely.
\end{condition}

Condition~\ref{con:integrability_overlap} requires only that
$0<e_0(X)<1$ almost surely, and allows different covariate distributions across populations
and accommodates random group sizes.

\subsection{Residualization and Neyman orthogonality}
\label{subsec:neyman_orthogonality}

When covariate distributions differ between populations, bias from estimating the pooled outcome regression need not cancel in a comparison of response residuals, so we residualize population membership as well.

Let $\mu_0(x)=E_P(Y\mid X=x)$ and $\tau(x)=m_1(x)-m_0(x)$. By iterated expectation, $\mu_0(x)=m_0(x)+e_0(x)\tau(x)$. Writing $\varepsilon=Y-m_D(X)$ gives
\[
 Y-\mu_0(X)=\{D-e_0(X)\}\tau(X)+\varepsilon,
\]
where $E_P(\varepsilon\mid X,D)=0$,
which is a partialling-out identity \citep{robinson1988root} with a coefficient $\tau(X)$ that may vary with $X$. For candidate nuisance functions $(\mu,e)$, define the \emph{residual product}
\begin{equation}
\label{eq:defU}
 U(W,\mu,e)=\{Y-\mu(X)\}\{D-e(X)\},
 \qquad U_0=U(W,\mu_0,e_0).
\end{equation}
Multiplying the partialling-out identity by $D-e_0(X)$ gives
\begin{equation}
\label{eq:conditional_moment_tau}
 E_P(U_0\mid X)=e_0(X)\{1-e_0(X)\}\tau(X).
\end{equation}
We therefore consider the conditional-moment hypotheses $H_0^{\mathrm m}:E_P(U_0\mid X)=0$ $P_X$-almost surely and $H_1^{\mathrm m}:P_X\{E_P(U_0\mid X)\ne0\}>0$, which Proposition~\ref{prop:population_stat} shows to be equivalent to the hypotheses in Eq.~\eqref{eq:null_original} under strict overlap. The factor $e_0(X)\{1-e_0(X)\}$ attenuates the contrast where either population is sparsely represented. The equivalence allows group-dependent conditional variances and error distributions, and the residual product involves no inverse-propensity weights. Furthermore, the population moment of $U$ is Neyman-orthogonal with respect to both nuisance functions. Observe that for $h_\mu,h_e\in L_2(P_X)$ and bounded measurable $f$, conditional centering gives
\begin{equation}
\label{eq:exact_orthogonal_remainder}
\begin{aligned}
 & E_P[\{U(W,\mu_0+h_\mu,e_0+h_e)-U_0\}f]
 \\ &=-E_P\{h_\mu(D-e_0)f\}-E_P\{(Y-\mu_0)h_e f\}+E_P(h_\mu h_e f)=E_P(h_\mu h_e f),
\end{aligned}
\end{equation}
with all functions evaluated at $X$.

Hence the Gateaux derivatives of $(\mu,e)\mapsto\allowbreak E_P\{U(W,\mu,e)f(X)\}$ are zero at $(\mu_0,e_0)$, which is Neyman orthogonality \citep{chernozhukov2018double}, and Eq.~\eqref{eq:exact_orthogonal_remainder} holds under both the null and alternatives. All terms are integrable because $|D-e_0(X)|\le1$ and $Y-\mu_0(X)\in L_2(P)$, and by the Cauchy--Schwarz inequality the remainder is at most $\|f\|_\infty\|h_\mu\|_{P_X,2}\|h_e\|_{P_X,2}$, where $\|h\|_{P_X,2}^2=E_Ph(X)^2$. The population bias therefore depends only on the product of the nuisance errors. Section~\ref{sec:null_theory} combines this property with control of the empirical score mean and covariance.

\subsection{Neyman-orthogonal regression discrepancy}
\label{subsec:rkhs_identification}

To test $E_P(U_0\mid X)=0$, we use the equivalent requirement that $E_P\{U_0f(X)\}=0$ for every bounded measurable $f$, which replaces estimation of the conditional mean with unconditional moments. We take $f$ in a reproducing kernel Hilbert space (RKHS), which combines these moments into a single measure of departure from the null and, for suitable kernels, preserves the equivalence. For instance, Gaussian and Laplace kernels on Euclidean spaces are $c_0$-universal and have this property \citep{sriperumbudur2011universality}; Supplementary Section~\ref{supp-app:c0_universality} defines $c_0$-universality and shows why it ensures identification.

Let $k$ be a fixed, measurable, real-valued, symmetric positive-semidefinite
kernel, chosen independently of the observed sample, with a separable
RKHS $\Hk$. Write $\Phi(x)=k(x,\cdot)$ for its canonical feature map
and let $\Fk=\{f\in\Hk:\|f\|_{\Hk}\le1\}$ denote the unit ball of $\Hk$.
The reproducing property gives
$\langle f,\Phi(x)\rangle_{\Hk}=f(x)$ for every $f\in\Hk$ and,
in particular, $\|\Phi(x)\|_{\Hk}^2=k(x,x)$.

To combine the unconditional moments into a single measure, we take
their largest absolute value over the unit ball $\Fk$. Under the
{integrability condition $E_P\{|U_0|\sqrt{k(X,X)}\}<\infty$,
we define the RKHS element $G_P=E_P\{U_0\Phi(X)\}\in\Hk$.}
By the reproducing property, for every $f\in\Hk$,
$E_P\{U_0f(X)\}=\langle G_P,f\rangle_{\Hk}$. Thus, $G_P$ is the
Riesz representer of the moment functional $f\mapsto E_P\{U_0f(X)\}$. Hilbert-space duality
and Eq.~\eqref{eq:conditional_moment_tau} imply that
\begin{equation}
\label{eq:G_dual}
\begin{aligned}
 \Delta(P):=\|G_P\|_{\Hk}
 &=\sup_{f\in\Fk}|E_P\{U_0f(X)\}|
 &=\|E_P[e_0(X)\{1-e_0(X)\}\tau(X)\Phi(X)]\|_{\Hk}.
\end{aligned}
\end{equation}
Under $H_0$ in Eq.~\eqref{eq:null_original}, $\Delta(P)=0$. For this quantity to distinguish $H_0$ from every admissible alternative,
the RKHS must contain a function $f$ for which $E_P\{U_0f(X)\}\ne0$
whenever $E_P(U_0\mid X)$ is nonzero on a set of positive $P_X$-measure.
This motivates Condition~\ref{con:identification} and leads to
Proposition~\ref{prop:population_stat}, which establishes that
$\Delta(P)>0$ if and only if $H_1$ holds.

\begin{condition}[Identification]
\label{con:identification}
The function $a(X)=E_P(U_0\mid X)$ belongs to $L_2(P_X)$. For every nonzero
$g\in L_2(P_X)$ with $E_P\{|g(X)|\sqrt{k(X,X)}\}<\infty$,
\begin{equation}
\label{eq:px_ispd}
 \iint g(x)k(x,x')g(x')\,dP_X(x)\,dP_X(x')>0.
\end{equation}
\end{condition}

The first requirement follows from
$E_Pa(X)^2\le E_PU_0^2\le E_P\{Y-\mu_0(X)\}^2\le E_PY^2<\infty$.
For bounded kernels, the second holds if $k$ is
integrally strictly positive definite. Gaussian and Laplace kernels on Euclidean spaces have
this property \citep{sriperumbudur2011universality}.

\begin{proposition}[Identification of regression equality]
\label{prop:population_stat}
Suppose Conditions~\ref{con:integrability_overlap} and
\ref{con:identification} hold and
$E_P\{|U_0|\sqrt{k(X,X)}\}<\infty$. Then $\Delta(P)=0$ if and only if
$H_0^{\mathrm m}$ holds, equivalently if and only if $H_0$ holds.
\end{proposition}

The proof is in Supplementary Section~\ref{supp-app:proof_population_identification}.
For a restricted class of alternatives, Condition~\ref{con:identification} can be
weakened by requiring strict positivity only for the nonzero functions
$g=e_0(1-e_0)\tau$ arising from that class. While $\Delta(P)$ thus
characterizes regression equality, its magnitude depends on the
propensity weighting in Eq.~\eqref{eq:G_dual}, rather than measuring an
unweighted distance between the regression functions.

\subsection{Test statistic and multiplier bootstrap}
\label{sec:sample}

For a normed-space-valued function $f$, write
$Qf=E_Qf$, $\|f\|_{Q,r}=(E_Q\|f\|^r)^{1/r}$ for $1\le r<\infty$,
$P_nf=n^{-1}\sum_{i=1}^n f(W_i)$, and
$\|f\|_n=(P_n\|f\|^2)^{1/2}$.
Using $(X_i,Y_i)_{i=1}^n$, fit $\widehat\mu$ for $\mu_0$.
Using $(X_i,D_i)_{i=1}^n$, fit $\widehat e$ for $e_0$.
We use finite-valued, jointly measurable predictors.
{Using all observations, define
\mbox{$\widehat U_i=\{Y_i-\widehat\mu(X_i)\}\{D_i-\widehat e(X_i)\}$},
$\widehat Z_i=\widehat U_i\Phi(X_i)$ and the empirical representer
$\widehat G=P_n\widehat Z$.}
The oracle scores are $Z=U_0\Phi(X)$ and $Z_i=U_{0i}\Phi(X_i)$,
where $U_{0i}=U(W_i,\mu_0,e_0)$. We define the test statistic by
{$T_n=\sqrt n\|\widehat G\|_{\Hk}$.}
With $\mathbf K=(k(X_i,X_j))_{i,j=1}^n$ and
$\widehat{\mathbf u}=(\widehat U_1,\ldots,\widehat U_n)^\top$, the
reproducing property gives the closed-form expression
$T_n^2=n^{-1}\widehat{\mathbf u}^{\top}\mathbf K\widehat{\mathbf u}$.
The statistic can therefore be computed directly from the full kernel
matrix, including its diagonal entries, using $O(n^2)$ kernel evaluations
and storage. No explicit RKHS representation or eigendecomposition
is required.

Let $\mathcal D_n$ be the $\sigma$-field generated by the
observations and fitted scores. Independently, draw
$\xi_1,\ldots,\xi_n\stackrel{\mathrm{iid}}{\sim}N(0,1)$ and set
\[
 T_n^*=\left\|n^{-1/2}\sum_{i=1}^n\xi_i(\widehat Z_i-\widehat G)\right\|_{\Hk}.
\]
Conditional on $\mathcal D_n$, the element inside the bootstrap norm is Gaussian
with mean zero and covariance
\begin{equation}
\label{eq:empirical_covariances}
 \widehat C_n=P_n\{(\widehat Z-\widehat G)\otimes
                          (\widehat Z-\widehat G)\},
\end{equation}
with the notation $(a\otimes b)h=\langle b,h\rangle_{\Hk}a$.
Empirical centering ensures that the bootstrap reflects variation around
the empirical mean of the fitted scores, which need not be zero under
the alternative. If
$\bar\xi=n^{-1}\sum_i\xi_i$, then
$(T_n^*)^2=n^{-1}\sum_{i,j=1}^n\widehat U_i\widehat U_j(\xi_i-\bar\xi)(\xi_j-\bar\xi)k(X_i,X_j)$.
The fitted nuisance functions and kernel matrix are held fixed across
bootstrap replications; only the multipliers are resampled.

Write $P^*(\cdot)=P(\cdot\mid\mathcal D_n)$ and
$E^*(\cdot)=E(\cdot\mid\mathcal D_n)$. The ideal multiplier $p$-value is
\begin{equation}
\label{eq:ideal_pvalue}
 p_n^*=P^*(T_n^*\ge T_n).
\end{equation}
For a deterministic integer $B\ge1$ and conditionally independent draws,
{the finite-$B$ multiplier $p$-value} is
\begin{equation}
\label{eq:pvalue}
 \widehat p_{n,B}=
 \frac{1+\sum_{b=1}^B\mathbf1\{T_{n,b}^*\ge T_n\}}{B+1}.
\end{equation}
We reject when $\widehat p_{n,B}\le\alpha$. Section~\ref{sec:null_theory} bounds the calibration error under $H_0$ in Eq.~\eqref{eq:null_original}, accounting
for nuisance estimation and the finite number $B$ of bootstrap replications.
When the dependence induced by fitting and testing on the same observations
is difficult to control, we can instead use cross-fitted scores, as
described in Supplementary Section~\ref{supp-app:crossfit}.

\subsection{Application to causal inference}
\label{sec:cate_application}

Estimating conditional average treatment effects (CATEs) with flexible
learners and many covariates has received substantial attention
\citep{nie2021quasi,semenova2023inference}, but global testing in this
setting is less developed. Existing nonparametric tests address zero or
homogeneous effects
\citep{crump2008nonparametric,chang2015nonparametric,dukes2026nonparametric}.
Under standard causal assumptions, regression equality is a statement about a
treatment effect, so NORD tests causal nulls directly, without
estimating the effect function. We show this for CATEs, conditional
local average treatment effects (LATEs), and sharp regression
discontinuity designs.

\subsubsection*{Conditional average treatment effects}

Let $D$ denote treatment, $X$ pretreatment covariates, and $Y(0),Y(1)$
integrable potential outcomes. Under consistency, $Y=DY(1)+(1-D)Y(0)$,
conditional ignorability, $\{Y(0),Y(1)\}\perp D\mid X$, and the overlap
condition in Condition~\ref{con:integrability_overlap}, the CATE is
$\tau_{\mathrm C}(x):=E\{Y(1)-Y(0)\mid X=x\}=m_1(x)-m_0(x)=\tau(x)$. A
zero CATE, $\tau_{\mathrm C}=0$ $P_X$-almost surely, is therefore exactly
the regression-equality null in Eq.~\eqref{eq:null_original}, and by
Eq.~\eqref{eq:conditional_moment_tau} under the conditions of
Proposition~\ref{prop:population_stat}, the RKHS discrepancy identifies
it even when the treatment groups have different conditional variances
and error distributions. The test of Section~\ref{sec:sample} applies
with $D$ as the population indicator and requires only the pooled
outcome regression and the treatment propensity. With many covariates,
regularized learners can be used subject to the conditions in
Section~\ref{sec:nuisance_methods}, and NORD and CF-NORD retain their
stated nuisance and calibration requirements.

\subsubsection*{Conditional local average treatment effects}

With a binary instrument $A$
\citep{imbens1994identification,frolich2007nonparametric}, let $D(a)$
denote binary treatment under instrument value $a$, and assume exclusion and
consistency, $Y=Y(D)$ and $D=D(A)$; conditional independence,
$\{Y(0),Y(1),D(0),D(1)\}\perp A\mid X$; monotonicity, $D(1)\ge D(0)$;
and instrument overlap, $0<\pi_0(X)<1$ with $\pi_0(x)=P(A=1\mid X=x)$,
all almost surely. For the complier event $\mathcal C=\{D(1)>D(0)\}$,
let $q_0(x):=P(\mathcal C\mid X=x)=E(D\mid A=1,X=x)-E(D\mid A=0,X=x)$,
assume relevance, $q_0(X)>0$ almost surely (no uniform positive lower
bound is required for null identification), and define the conditional LATE
$\tau_{\mathrm L}(x):=E\{Y(1)-Y(0)\mid\mathcal C,X=x\}$. Replacing $D$
by $A$ in the residual product, with the pooled outcome regression
$\mu_0(x)=E(Y\mid X=x)$, gives
$U_0^{\mathrm{IV}}=\{Y-\mu_0(X)\}\{A-\pi_0(X)\}$ and
\begin{equation}
\label{eq:late_conditional_moment}
\begin{aligned}
 E(U_0^{\mathrm{IV}}\mid X)
 &=\pi_0(X)\{1-\pi_0(X)\}
 E[\{D(1)-D(0)\}\{Y(1)-Y(0)\}\mid X]\\
 &=\pi_0(X)\{1-\pi_0(X)\}q_0(X)\tau_{\mathrm L}(X),
\end{aligned}
\end{equation}
since conditional independence and exclusion identify the first
expectation as the difference of the instrument-specific outcome means,
and monotonicity gives $D(1)-D(0)=\mathbf 1_{\mathcal C}$. Under the
conditions of Proposition~\ref{prop:population_stat} applied to
$(X,A,Y)$, the RKHS discrepancy is therefore zero if and only if
$\tau_{\mathrm L}=0$ $P_X$-almost surely. NORD and CF-NORD thus test a
zero conditional LATE with $A$ as the population indicator, estimating
only $\mu_0$ and $\pi_0$: neither the first-stage function $q_0$ nor a
ratio estimator of the LATE is needed. Their moment, nuisance and
calibration conditions must hold for these instrument-based scores.

\subsubsection*{Sharp regression discontinuity designs}

Regression discontinuity (RD) designs fit the same framework under
local randomization in a fixed window around the cutoff
\citep{cattaneo2022regression}. Let $R$ be the running variable, $c$ the
cutoff, $A=D=\mathbf 1\{R\ge c\}$, and $X$ pretreatment covariates
excluding $R$. Fix a window half-width $h>0$ independently of the analysis sample,
with $P(|R-c|\le h)>0$, and let $P_h=P(\cdot\mid |R-c|\le h)$, with
expectation $E_h$ and covariate marginal $P_{X,h}$. Assume consistency,
$Y=AY(1)+(1-A)Y(0)$; local randomization, $\{Y(0),Y(1)\}\perp A\mid X$
under $P_h$; and overlap, $0<\pi_h(X)<1$ almost surely, where
$\pi_h(x)=P_h(A=1\mid X=x)$. The null of interest is
$H_0^{\mathrm{RD},h}:\tau_h=0$ $P_{X,h}$-almost surely, where $\tau_h(x)=E_h\{Y(1)-Y(0)\mid X=x\}$.
Here $\tau_h$ averages over the window rather than targeting the effect
at the cutoff, as continuity-based analyses do. With
$\mu_h(x)=E_h(Y\mid X=x)$ and
$U_0^{\mathrm{RD}}=\{Y-\mu_h(X)\}\{A-\pi_h(X)\}$, we have
$E_h(U_0^{\mathrm{RD}}\mid X)=\pi_h(X)\{1-\pi_h(X)\}\tau_h(X)$, so under
the conditions of Proposition~\ref{prop:population_stat} for $P_h$,
$\|E_h\{U_0^{\mathrm{RD}}\Phi(X)\}\|_{\Hk}=0$ if and only if
$H_0^{\mathrm{RD},h}$ holds. NORD and CF-NORD therefore test this null
by applying the procedure in Section~\ref{sec:sample} to the
observations with $|R-c|\le h$, with $A$ as the population indicator,
provided their moment, nuisance and calibration conditions hold under
$P_h$. 

\section{Null Calibration of the Test Statistic}
\label{sec:null_theory}

In this section, we establish validity of the proposed test while
accounting for nuisance estimation and multiplier bootstrap calibration.
The analysis uses the norm of a centered Gaussian element as a common
reference for the test statistic and its bootstrap counterpart.
Theorem~\ref{thm:finite_sample_null_control} bounds the calibration error
in terms of the Gaussian approximation error for the oracle statistic
and the errors introduced by nuisance estimation, without specifying
a nuisance learner.
Proposition~\ref{prop:full_sample_asymptotic_validity} then gives conditions
for asymptotic validity under a fixed law when the same observations
are used for nuisance fitting and testing.
The oracle approximation results, explicit quantitative bounds, and
proofs are given in Supplementary Section~\ref{supp-app:proofs_null}.

For the remainder of the paper, write $U=U_0$ for the oracle
residual product in Eq.~\eqref{eq:defU}. Its RKHS score is $Z=U\Phi(X)$,
with independent copies $Z_i=U_i\Phi(X_i)$.
We study calibration under $H_0^{\mathrm m}$, and use strict overlap only for its equivalence to the regression null
$H_0$ in Eq.~\eqref{eq:null_original}. Calibration itself does not require
strict overlap.

\begin{condition}[Square-integrable oracle score]
\label{con:kernel_moment}
The oracle score satisfies
\[
 E_P\|Z\|_{\Hk}^2=E_P\{U^2k(X,X)\}<\infty.
\]
\end{condition}

For $s\in\{2,3,4\}$, define the oracle moments
\begin{equation}
 b_{s,P}=(E_P\|Z\|_{\Hk}^s)^{1/s}.
 \label{eq:oracle_moment_definition}
\end{equation}
The higher moments may be infinite unless specified otherwise.
Under $H_0^{\mathrm m}$, we have $E_P(U\mid X)=0$ and hence $E_PZ=0$.
Together with Condition~\ref{con:kernel_moment}, this ensures that $Z$
has a positive semidefinite, trace-class covariance operator given by
\begin{equation}
 C_P=E\{(Z-EZ)\otimes(Z-EZ)\}=E(Z\otimes Z),
 \qquad \tr(C_P)=b_{2,P}^2.
 \label{eq:cov_operator}
\end{equation}
We write $\|A\|_1$ for the trace norm of a trace-class operator $A$.
Let $\mathbb Z_P$ be a centered Gaussian random element in $\Hk$
with covariance operator $C_P$, and define
\begin{align}
 F_P(t)&=\Pr\{\|\mathbb Z_P\|_{\Hk}\le t\},
 \label{eq:defFP}\\
 \omega_P(a)&=\sup_{t\in\mathbb R}
 \Pr\{|\|\mathbb Z_P\|_{\Hk}-t|\le a\},\qquad a>0,
 \qquad \omega_P(0)=0.
 \label{eq:gaussian_anti_concentration}
\end{align}
When $C_P\ne0$, $F_P$ is continuous and strictly increasing on
$(0,\infty)$ by Lemma~\ref{supp-lem:gaussian_norm}.
Write $\lambda_{P,1}\ge\lambda_{P,2}\ge\cdots\ge0$ for the covariance
eigenvalues, padded by zeros in finite rank, and put
\begin{equation}
 \mathfrak s_P
 =\left[\tr(C_P^2)\{\tr(C_P^2)-\lambda_{P,1}^2\}\right]^{1/4}.
 \label{eq:gaussian_spectral_scale}
\end{equation}
This scale is positive exactly when $\operatorname{rank}(C_P)\ge2$.

\subsection{Finite-sample calibration of the test statistic}
\label{subsec:finite_sample_null}

Estimating the nuisance functions affects both the empirical mean of
the RKHS scores and the covariance of the multiplier bootstrap. The following result separates these two sources of error
from the Gaussian approximation error for the oracle statistic.

\begin{theorem}[Finite-sample null calibration]
\label{thm:finite_sample_null_control}
Suppose that $H_0^{\mathrm m}$ and
Condition~\ref{con:kernel_moment} hold, with $C_P\ne0$.
Let $\widehat C_n$ be the multiplier covariance in
Eq.~\eqref{eq:empirical_covariances}.
There is a universal constant $C<\infty$ such that, for all
$\rho,\zeta\ge0$,
\begin{align}
 \sup_{u\in[0,1]}|P(p_n^*\le u)-u|
 &\le \sup_{t\in\mathbb R}
 \left|P\{\sqrt n\|P_nZ\|_{\Hk}\le t\}-F_P(t)\right|
 +\omega_P(\rho)\notag\\
 &\quad+C\begin{cases}
  \sqrt{\zeta/\lambda_{P,1}},&\operatorname{rank}(C_P)=1,\\[1mm]
  \zeta/\mathfrak s_P,&\operatorname{rank}(C_P)\ge2,
 \end{cases}\notag\\
 &\quad+P\left\{\sqrt n\|P_n(\widehat Z-Z)\|_{\Hk}>\rho
       \ \text{or}\ \|\widehat C_n-C_P\|_1>\zeta\right\}.
 \label{eq:finite_pvalue_uniform}
\end{align}
For every deterministic integer $B\ge1$ and $\alpha\in(0,1)$,
the {finite-$B$ multiplier} $p$-value in Eq.~\eqref{eq:pvalue} satisfies
\begin{equation}
 \left|P(\widehat p_{n,B}\le\alpha)
   -\frac{\lfloor\alpha(B+1)\rfloor}{B+1}\right|
 \le \sup_{u\in[0,1]}|P(p_n^*\le u)-u|.
 \label{eq:finite_B_nonasymptotic}
\end{equation}
Consequently, the rejection probability is at most $\alpha$ plus the
right-hand side of Eq.~\eqref{eq:finite_pvalue_uniform}. Its absolute distance
from $\alpha$ is at most that bound plus $1/(B+1)$. 
\end{theorem}
{The proof is given in Supplementary
Section~\ref{supp-app:proof_finite_sample_null_control}.
The final probability in Eq.~\eqref{eq:finite_pvalue_uniform} controls
the score-mean and covariance errors when observations are reused for
fitting and testing. A score-mean error of at most $\rho$ changes Gaussian
tail probabilities by at most $\omega_P(\rho)$, while the trace-norm error
controls covariance approximation. The covariance ranks may differ,
allowing finite-rank empirical covariances to approximate infinite-rank
oracle covariances. The Gaussian reference $F_P$ is used only in the
analysis; the procedure draws multipliers using the fitted scores defined above.}

The dependence of the bound in Theorem~\ref{thm:finite_sample_null_control}
on the oracle covariance reflects the greater sensitivity of calibration
near degeneracy. We require $C_P\ne0$ to exclude an identically zero
Gaussian reference. Under the null, when $k(X,X)>0$ almost surely,
this is equivalent to $P(U\ne0)>0$, {so the requirement excludes $U=0$ almost surely}.

\subsection{NORD nuisance fitting}
\label{subsec:full_sample_fitting}
Next, we study the errors in
Theorem~\ref{thm:finite_sample_null_control} when the entire sample is
used both to fit the nuisance functions and to compute the test statistic.
While Neyman orthogonality controls the population bias through the
product of the nuisance estimation errors, we also need to control the
empirical error arising from sample reuse and the effect of nuisance
estimation on the multiplier covariance.

For observation $W_i=(X_i,D_i,Y_i)$, the fitted and oracle scores are
$\widehat Z_i=U(W_i,\widehat\mu,\widehat e)\Phi(X_i)$ and
$Z_i=U(W_i,\mu_0,e_0)\Phi(X_i)$, where $U$ is the residual product in
Eq.~\eqref{eq:defU} and $\Phi(x)=k(x,\cdot)$ is the feature map into
the RKHS $\Hk$. Their empirical
mean difference is $P_n(\widehat Z-Z)=n^{-1}\sum_{i=1}^n(\widehat Z_i-Z_i)$.
Define the scaled score-mean error $R_n$ and the empirical variance
$Q_n$ of the score errors by
\begin{equation}
 R_n=\sqrt n\,\|P_n(\widehat Z-Z)\|_{\Hk},\qquad
 Q_n=\frac1n\sum_{i=1}^n
 \big\|(\widehat Z_i-Z_i)-P_n(\widehat Z-Z)\big\|_{\Hk}^2.
 \label{eq:score_interfaces}
\end{equation}
Suppose that the law and kernel are fixed, $H_0^{\mathrm m}$ and
Condition~\ref{con:kernel_moment} hold, and $C_P\ne0$.
Supplementary Proposition~\ref{supp-prop:general_nord_asymptotic_validity} then gives asymptotic calibration whenever
$R_n=o_P(1)$ and $Q_n=o_P(1)$.

We verify these limits by controlling the score errors uniformly over
deterministic classes containing the fitted nuisance functions. Supplementary
Condition~\ref{supp-con:full_sample_nuisance_rate} requires that, with
probability at least $1-\eta_n$, the fitted functions belong to localized
classes $\mathcal M_n$ and $\mathcal E_n$. Their population
$L_2(P_X)$ prediction errors are bounded by $r_{\mu,n}$ and
$r_{e,n}$, respectively. Define
\begin{equation}
 \mathcal A_n=\{U(\cdot,m,e)-U(\cdot,\mu_0,e_0):
                      m\in\mathcal M_n,\ e\in\mathcal E_n\},
 \label{eq:defcalA}
\end{equation}
where $U$ is defined in Eq.~\eqref{eq:defU}.
Uniform control over Eq.~\eqref{eq:defcalA} accounts for the dependence
between the fitted functions and the observations used to compute the
statistic.

The class $\mathcal A_n$ is scalar-valued; its corresponding class
of RKHS score differences is $\{a(W)\Phi(X):a\in\mathcal A_n\}$.
{We impose the following condition on $\mathcal A_n$.}

\begin{condition}[Uniform entropy and envelope integrability]
\label{con:full_sample_entropy}
For each $n$, the class $\mathcal A_n$ admits a finite-valued
measurable envelope $\mathsf F_n:\mathcal W\to\lbrack 0,\infty)$, meaning that
\begin{equation}
 |a(w)|\le\mathsf F_n(w)
 \quad\text{for every }a\in\mathcal A_n,\ w\in\mathcal W.
 \label{eq:nuisance_envelope_definition}
\end{equation}
Its uniform entropy integral is finite:
\begin{equation}
 \begin{split}
 \mathcal H_n(\epsilon)
 =\sup_Q\log N\bigl(
       \epsilon\|\mathsf F_n\|_{Q,2},\mathcal A_n,L_2(Q)\bigr),\quad 
 J_n=\int_0^1\sqrt{1+\mathcal H_n(\epsilon)}\,d\epsilon<\infty.
 \end{split}
 \label{eq:nuisance_entropy_integral}
\end{equation}
Here $Q$ ranges over finitely supported probability measures on
$\mathcal W=\mathcal X\times\{0,1\}\times\mathbb R$, and
$N(t,\mathcal A_n,L_2(Q))$ is the minimum number of closed
$L_2(Q)$ balls of radius $t>0$, with centers in $\mathcal A_n$,
needed to cover that class; the
logarithmic covering number is zero when
$\|\mathsf F_n\|_{Q,2}=0$. The envelope also satisfies
{$h_{2,n}^2=E_P\{k(X,X)\mathsf F_n(W)^2\}<\infty$.}
\end{condition}

Thus $h_{2,n}$ is the $L_2(P)$ norm of the envelope after
multiplication by $\|\Phi(X)\|_{\Hk}$, and $J_n\ge1$.
Condition~\ref{supp-con:full_sample_nuisance_rate}(ii) in the supplement
uses this general entropy requirement; Eq.~\eqref{supp-eq:nuisance_vc_entropy}
gives a sufficient logarithmic covering bound. Proposition~\ref{prop:full_sample_asymptotic_validity} gives sufficient
conditions on the fitted nuisance functions for the two score-error
limits in Supplementary Proposition~\ref{supp-prop:general_nord_asymptotic_validity}.

\begin{proposition}[Asymptotic validity under NORD fitting]
\label{prop:full_sample_asymptotic_validity}
Fix a law $P$ and a kernel $k$ satisfying $H_0^{\mathrm m}$,
Condition~\ref{con:kernel_moment} ($E_P\|Z\|_{\Hk}^2<\infty$), and $C_P\ne0$.
Suppose Condition~\ref{supp-con:full_sample_nuisance_rate} holds, and $\sup_x k(x,x)\le\kappa^2$ for fixed
$\kappa$ and envelope moment order $r=2$, using the general entropy
requirement of Condition~\ref{con:full_sample_entropy}, and
\begin{equation}
 \eta_n+\sqrt n\,r_{\mu,n}r_{e,n}+h_{2,n}J_n
  \to  0.
 \label{eq:full_sample_asymptotic_conditions}
\end{equation}
Then $R_n=o_P(1)$ and $Q_n=o_P(1)$. Consequently,
$\sup_{u\in[0,1]}|P(p_n^*\le u)-u|\to0$.
For every deterministic sequence of positive integers $B_n$ and
fixed $\alpha\in(0,1)$,
\begin{equation}
 P(\widehat p_{n,B_n}\le\alpha)
 =\frac{\lfloor\alpha(B_n+1)\rfloor}{B_n+1}+o(1).
 \label{eq:full_sample_finite_B}
\end{equation}
In particular, the rejection probability converges to $\alpha$
when $B_n\to\infty$.
\end{proposition}

{The conditions in Eq.~\eqref{eq:full_sample_asymptotic_conditions}
control membership in the localized classes, the population product bias
and the empirical score process, respectively. The last condition also
controls the score covariance perturbation. Prediction consistency alone
does not ensure that a pointwise envelope of the localized class shrinks;
Proposition~\ref{supp-prop:bounded_complexity_full_sample} gives an alternative
under a common entropy bound. Supplementary
Section~\ref{supp-app:nord_condition_interpretation} explains these requirements
and gives a power-law entropy example.}

Theorem~\ref{supp-thm:explicit_finite_sample_null_rate} in the supplement
gives explicit moment and entropy bounds for the errors in
Eq.~\eqref{eq:finite_pvalue_uniform}. For infinite-rank kernels, its
covariance bounds also involve spectral tails. These enter the analysis
but do not require truncation of the statistic. Since nuisance
estimation and covariance approximation contribute to the calibration
error, the overall rate need not be $n^{-1/2}$, even when the oracle
Gaussian approximation has that order.

\subsection{Calibration with specific learners}
\label{sec:nuisance_methods}

{
Throughout this subsection, the law and bounded kernel are fixed,
$H_0^{\mathrm m}$ holds, $C_P\ne0$, and the outcome residual has a finite
second moment. Outcome and propensity predictions are projected onto
$[-M_Y,M_Y]$ and $[0,1]$, respectively, with
$\|\mu_0\|_\infty\le M_Y<\infty$. The prediction classes and their
deterministic localizations are pointwise measurable. Projection does
not increase population, empirical or uniform prediction errors when
the target lies in the stated interval.
Supplementary Section~\ref{supp-app:nuisance_rate_verification} gives the
learner-specific conditions and rates.
Prediction theory often provides bounds on prediction error for a new
observation. Because NORD computes scores on the same observations used to
fit the nuisance functions, our analysis requires bounds on in-sample
prediction error. We establish these bounds separately for each learner
considered here.

\emph{Linear and logistic Lasso.}
For sparse linear outcome and logistic propensity models
\citep{tibshirani1996regression,vandegeer2008highdimensional},
Supplementary Eq.~\eqref{supp-eq:lasso_calibration_terms} translates prediction
and coefficient-error bounds into calibration bounds. With $p$
covariates and at most $s$ nonzero coefficients in either model,
including the intercept, a sufficient product-error condition is
$s\log(2p/\delta_n)=o(\sqrt n)$, where $\delta_n$ bounds each
loss-gradient event's failure probability. The entropy argument also
requires $s^2p\log(2p/\delta_n)=o(n)$, and the design and gradient
failure probabilities must vanish. These conditions retain the
supplement's model, bounded-regressor, compatibility, population norm
comparison, residual and predictor-range assumptions.
Under its stated assumptions,
{Proposition~\ref{supp-prop:lasso_growing_dictionary_validity}} gives a sharper
direct argument, avoiding the population norm comparison and replacing
the dimension-dependent entropy bound with separate nuisance-rate conditions. It distinguishes the two nuisance
rates through conditional centering when the propensity fit uses only
{the covariates and population indicators.}
Thus the generic entropy calculation is a sufficient route, rather
than a necessary restriction on the number of candidate regressors.

\emph{CART forests.}
In Proposition~\ref{supp-prop:forest_logistic_validity}, we bound the empirical prediction error and the RKHS
score contribution of a CART forest used to estimate the pooled outcome
regression. The number of trees $J_n$ may grow with $n$. Each tree is grown
on $s_n$ observations drawn uniformly without replacement. Under the impurity
decrease and distributional conditions in Corollary~1 of
\citet{chi2022asymptotic}, the single-tree prediction risk decays polynomially
in $s_n$ at the depth specified in Proposition~\ref{supp-prop:forest_logistic_validity}. We fit the propensity by logistic Lasso as in Lemma~\ref{supp-lem:logistic_lasso_propensity_bound}. For a correctly
specified model with a bounded number of nonzero coefficients, the number
of candidate propensity regressors may grow polynomially in $s_n$.
Suppose the empirical compatibility condition in Supplementary Eq.~\eqref{supp-eq:learner_empirical_compatibility}
holds with probability tending to one and the constants in Lemma~\ref{supp-lem:logistic_lasso_propensity_bound} are
uniform in $n$. Taking $\delta=1/s_n$ in the penalty as in Supplementary
Section~\ref{supp-app:nuisance_rate_verification}, we obtain the empirical prediction bound
$\|\widehat e-e_0\|_n=O_P(\sqrt{\log(s_n)/n})$.
Combining this rate with the forest bounds, we obtain $R_n=o_P(1)$ and
$Q_n=o_P(1)$ when $s_n\to\infty$ and $s_n=o(\sqrt n)$.
We then apply Supplementary Proposition~\ref{supp-prop:general_nord_asymptotic_validity} to establish asymptotic
calibration for NORD with a CART outcome forest and a logistic Lasso
propensity fit.

\emph{Deep neural network.}
We fit the pooled outcome mean by the penalized ReLU estimator in
Eq.~(3.5) of \citet{bhattacharya2024interaction} and the propensity by
logistic Lasso on the same sample. Suppose the pooled regression function
$\mu_0$ follows the two-way nonparametric interaction model in Eq.~(3.1)
of \citet{bhattacharya2024interaction}, defined in our notation in
Supplementary Section~\ref{supp-app:proof_dnn_nuisance_bound}. Each component involves $q$ of the $p_n$
candidate covariates, with $q=1$ for a main effect and $q=2$ for a pairwise
interaction. For each order $q$, $s_{q,n}$ counts the nonzero components
and $\beta_q>0$ is their H\"older smoothness exponent.

Under the smoothness, design and restricted strong convexity conditions
in Supplementary Section~\ref{supp-app:nuisance_rate_verification}, we establish in Proposition~\ref{supp-prop:dnn_full_sample_validity} the in-sample
prediction bound $\|\widehat\mu-\mu_0\|_n=O_P(r_{\mu,n})$, where
\[
 r_{\mu,n}^2=\sum_{q=1}^2 s_{q,n}
 \left\{n^{-2\beta_q/(2\beta_q+q)}\log^4(\mathrm e n)
              +\frac{\log(\mathrm e p_n)}{n}\right\}.
\]
We also show that the contribution of the outcome fit to the same-sample
RKHS score is $O_P(r_{\mu,n}+\sqrt n\,r_{\mu,n}^2)$.
For $p_{e,n}$ candidate propensity regressors and $s_{e,n}$ nonzero
coefficients, put $A_{e,n}=(1\vee s_{e,n})\log(2p_{e,n}n^2)$.
Under the assumptions of Supplementary Section~\ref{supp-app:nuisance_rate_verification}, we combine the outcome
and propensity bounds to obtain $R_n=o_P(1)$ and $Q_n=o_P(1)$ if
$\sqrt n\,r_{\mu,n}^2\to0$, $r_{\mu,n}\sqrt{A_{e,n}}\to0$ and
$A_{e,n}/n\to0$.

When the NORD conditions cannot be verified, CF-NORD remains available
under its stated prediction and product-error conditions in
Supplementary Section~\ref{supp-app:crossfit}; cross-fitting does not supply
missing prediction rates.
}

\section{Power under Alternatives}
\label{sec:power_limits}

We give a finite-sample power bound relating the RKHS discrepancy to
oracle variability and nuisance estimation error. In a fixed Gaussian
regression model, matching lower and upper bounds then establish that
the proposed test attains the minimax separation order $n^{-1/2}$ in
this discrepancy.

\subsection{Finite-sample power}
\label{sec:power}

Let $\mathcal P_1(c)$ be a nonempty class of pooled i.i.d.\ laws for which
$G_P=E_PZ$ exists and $\Delta(P)\ge c>0$.
With $R_n$ and $Q_n$ as in Eq.~\eqref{eq:score_interfaces},
suppose that, for finite $v,\rho,s\ge0$ and $\varepsilon\in[0,1]$,
\begin{equation}
\label{eq:power_moment_event}
 E_P\|Z-G_P\|_{\Hk}^2\le v^2,\qquad
 P\{R_n\le\rho,\ Q_n\le s^2\}\ge1-\varepsilon,
 \qquad P\in\mathcal P_1(c).
\end{equation}
We assume that these bounds hold uniformly over the alternative class, with $v$, $\rho$, $s$, and $\varepsilon$ allowed to depend on $n$.
For $u\in(0,1)$, define
\begin{equation}
\label{eq:c_alpha_definition}
 c_u=\min\left\{u^{-1},\ 1+\sqrt{2(1-u)/u},\ c_u^{\mathrm G}\right\},
\end{equation}
where $c_u^{\mathrm G}>1$ solves
$c_u^{\mathrm G}-1-\log c_u^{\mathrm G}=2\log(1/u)$.
These constants convert a Gaussian covariance trace into an upper-tail
bound; see Lemma~\ref{supp-lem:gaussian_trace_tail}.

\begin{theorem}[Finite-sample power]
\label{thm:local_alt_power}
Under Eq.~\eqref{eq:power_moment_event}, let $\alpha\in(0,1)$ and $t>0$ satisfy {$b(t)=\sqrt nc-t-\rho>0$.}
Then
\begin{equation}
 \inf_{P\in\mathcal P_1(c)}P(p_n^*\le\alpha)
 \ge1-\varepsilon-\frac{v^2}{v^2+t^2}
       -c_\alpha\frac{(v+s)^2}{b(t)^2}.
 \label{eq:power_bound}
\end{equation}
For a deterministic integer $B\ge1$, let
$m=\lfloor\alpha(B+1)\rfloor$. If $m=0$, the
{finite-$B$ multiplier} test never rejects. If $m\ge1$, then for every $u\in(0,1)$,
\begin{equation}
\label{eq:finite_B_power}
 \begin{split}
 \inf_{P\in\mathcal P_1(c)}P(\widehat p_{n,B}\le\alpha)
 \ge{}&P\{\operatorname{Bin}(B,u)\le m-1\}\\
 &\times\left[1-\varepsilon-\frac{v^2}{v^2+t^2}
       -c_u\frac{(v+s)^2}{b(t)^2}\right]_+,
 \end{split}
\end{equation}
where $[x]_+=\max(x,0)$.
\end{theorem}

{The proof is given in Supplementary Section~\ref{supp-app:proof_finite_power}.
In Eq.~\eqref{eq:power_bound}, $\varepsilon$ bounds the probability that the nuisance estimation bounds fail,
and $v^2/(v^2+t^2)$ bounds a downward fluctuation exceeding $t$ in the
oracle mean's root-$n$ projection along $G_P$.
Outside these events, the statistic is at least
$b(t)=\sqrt n\,c-t-\rho$. The remaining term bounds the probability
that the bootstrap threshold exceeds this signal, incorporating oracle
variation $v$ and nuisance variation $s$. Only a covariance trace bound
is required, without Gaussian approximation under the alternative.
The bound can be optimized over $0<t<\sqrt nc-\rho$ and, for the
{finite-$B$ multiplier} test, $u\in(0,1)$. The binomial factor in
Eq.~\eqref{eq:finite_B_power} bounds the conditional rejection
probability from below whenever $p_n^*\le u$.}

\subsection{Minimax separation in a fixed Gaussian model}
\label{sec:detection_scale}

We consider a family of Gaussian
regression models with fixed population proportion $p_D\in(0,1)$,
noise standard deviation $\sigma>0$, and covariate distribution $Q$.
Let $k$ be a fixed bounded measurable kernel with separable RKHS,
$\sup_x k(x,x)\le\kappa^2<\infty$, satisfying
Eq.~\eqref{eq:px_ispd} for every nonzero $f\in L_2(Q)$.
For $g\in L_2(Q)$, define $P_g$ {by $Y=(D-p_D)g(X)+\epsilon$, where
$X\sim Q$, $D\sim\operatorname{Bernoulli}(p_D)$ and
$\epsilon\sim N(0,\sigma^2)$ are mutually independent.} In this family, the regression contrast is
$m_1-m_0=g$, whereas the pooled nuisance functions are $\mu_0=0$ and $e_0=p_D$.
Writing $T_kf(x)=\int k(x,x')f(x')\,dQ(x')$, we have
{$\Delta(P_g)=p_D(1-p_D)\langle g,T_kg\rangle_{L_2(Q)}^{1/2}$.}
The null corresponds to $g=0$. For a fixed $L>0$, we consider
the alternative class
$\mathcal P_L(c)=\{P_g:\|g\|_{L_2(Q)}\le L,\ \Delta(P_g)\ge c\}$.
The $L_2(Q)$ bound on $g$ ensures that the response second moments are uniformly bounded.
If $\lambda_1=\|T_k\|_{\mathrm{op}}$, this class is nonempty exactly
when $0<c\le p_D(1-p_D)\sqrt{\lambda_1}L$.
We estimate the constant nuisance functions using the NORD intercepts
$\widehat\mu(x)=\overline Y$ and $\widehat e(x)=\overline D$.

\begin{proposition}[Minimax separation rate in the Gaussian regression model]
\label{prop:gaussian_rate_optimality}
Let $\alpha\in(0,1)$ and $\beta\in(0,1-\alpha)$.
There are constants $0<c_-<c_+<\infty$, depending only on
$\alpha,\beta$ and the fixed model quantities, such that the following hold.
Every sequence of possibly randomized tests $0\le\psi_n\le1$ with
$\limsup_nE_{P_0^{\otimes n}}\psi_n\le\alpha$ satisfies
\begin{equation}
 \limsup_{n\to\infty}
 \inf_{P\in\mathcal P_L(c_-/\sqrt n)}E_{P^{\otimes n}}\psi_n
 \le\frac{1+\alpha-\beta}{2}<1-\beta.
 \label{eq:gaussian_rate_lower}
\end{equation}
For these fitted nuisance functions,
\begin{equation}
\label{eq:gaussian_rate_upper}
 \begin{split}
 P_0(p_n^*\le\alpha) \to  \alpha,\quad 
 \liminf_{n\to\infty}
 \inf_{P\in\mathcal P_L(c_+/\sqrt n)}P(p_n^*\le\alpha)\ge1-\beta.
 \end{split}
\end{equation}
For every deterministic sequence of integers $B_n\ge1$,
\begin{equation}
 P_0(\widehat p_{n,B_n}\le\alpha)
 =\frac{\lfloor\alpha(B_n+1)\rfloor}{B_n+1}+o(1).
 \label{eq:gaussian_rate_finite_B}
\end{equation}
If $\lfloor\alpha(B_n+1)\rfloor\ge1$ eventually, the power conclusion
in Eq.~\eqref{eq:gaussian_rate_upper} also holds for $\widehat p_{n,B_n}$,
with the same $c_+$.
\end{proposition}

The proof is given in Supplementary Section~\ref{supp-app:proof_gaussian_rate}.
Together, the matching lower and upper bounds establish the minimax separation
order $n^{-1/2}$ in $\Delta$ on this alternative class,
among tests with asymptotic size at most $\alpha$. The intercept fits satisfy
$ER_n=O(n^{-1/2})$ and $EQ_n=O(n^{-1})$ uniformly over
$\|g\|_{L_2(Q)}\le L$, so nuisance estimation does not affect this rate. The same separation
order is attained by other nuisance fits satisfying $R_n=o_P(1)$ and
$Q_n=o_P(1)$ uniformly over this $L_2(Q)$ ball. This rate concerns the
kernel discrepancy $\Delta$ for fixed $k$ and $Q$; a separation rate in
the $L_2(Q)$ norm of the contrast would require additional restrictions
on the alternatives and the spectrum of $T_k$.

\section{Numerical Studies}
\label{sec:numerical_studies}

We conduct experiments to examine whether the proposed test maintains nominal size with
different nuisance learners and how NORD fitting affects
power relative to a single training--testing split. Detailed specifications and additional results
are given in Supplementary Section~\ref{supp-app:numerical}.

\subsection{Design}
\label{sec:simu}

We generate $n=400$ independent observations with covariates
$X\sim N_p(0,\Sigma)$, where $p\in\{20,50\}$ and
$\Sigma_{jk}=0.5^{|j-k|}$.
To obtain different covariate distributions in the two populations, let
$V_j=2\Phi_{\mathrm N}(X_j)-1$, where $\Phi_{\mathrm N}$ is the standard
normal cdf, {and set $e_0(X)=\tfrac12+0.10V_1+0.15(V_2^2-\tfrac13)$,
with $D\mid X\sim\operatorname{Bernoulli}\{e_0(X)\}$.}
This gives $P(D=1)=1/2$ and $0.35<e_0(X)<0.70$, so the two populations have
different covariate distributions but common support. We generate $Y=b(X)+Da f(X)+\varepsilon$, with independent
$\varepsilon\sim N(0,1)$. Thus $m_1-m_0=af$, with $a=0$
corresponding to the null. The pooled regression is $\mu_0=b+ae_0f$,
so increasing $a$ changes both the signal and the nuisance function
to be estimated. The amplitude $a$ is not the RKHS discrepancy
$\Delta(P)$ in Eq.~\eqref{eq:G_dual}. 

We use four forms for $b$ and $f$: additive, pairwise product,
sine composition, and sparse hierarchical composition. The first three
involve all $p$ coordinates, whereas the hierarchical structure
uses only the first eight. An independent reference sample
is used to normalize the functions across structures within each
dimension; Section~\ref{supp-app:simulation_design} gives the definitions and
normalization. The signal scale also changes with $p$, so the two
dimensions represent distinct simulation settings. They do not isolate
the effect of increasing the covariate dimension.

We evaluate empirical size and power at nominal level $0.05$,
using $300$ replications for each amplitude $
 a\in\{0,0.1,0.2,0.3,0.5,0.8,1.2,1.6,2.5,4,6,20\}$.
The outcome learners are additive cubic splines, random forests,
Lasso, and a deep neural network (DNN). We estimate the propensity
using spline logistic regression on the first two coordinates
and clip its predictions to $[0.01,0.99]$. Thus, the propensity
learner is given the coordinates on which the true propensity
depends. 

We use the Gaussian kernel
$k_h(x,x')=\exp\{-\|x-x'\|_2^2/(2h^2)\}$, where $h^2$ is the
median of the positive squared pairwise distances in the testing
sample, and $200$ centered Gaussian multiplier replications. We compare NORD
fitting with a single split into approximately equal training and
testing halves. The single-split procedure uses only the testing half. The split is not swapped. We also include the
procedure of \citet{yan2025machine}, denoted ``Yan'', and an oracle
procedure using the true nuisance functions. We additionally compare with the generalized covariance measure
(GCM) of \citet{shah2020hardness}, using the same full-sample outcome
and propensity fits as NORD.
We also include the projected covariance measure (PCM) of
\citet{lundborg2024projected}, using random-forest code taken directly
from the code supplied with the original paper. PCM has inflated
empirical null rejection rates in these random-forest comparisons,
preventing a power comparison at a common type-I error
(Supplementary Section~\ref{supp-app:pcm_comparison}).

The bandwidth is selected from the testing covariates, so these
experiments assess an implementation beyond the fixed-kernel theory.

\subsection{Size and power}
\label{sec:simulation_dimension}

\begin{figure}[htbp]
\centering
\includegraphics[width=0.80\linewidth,trim=0 4bp 0 1bp,clip]{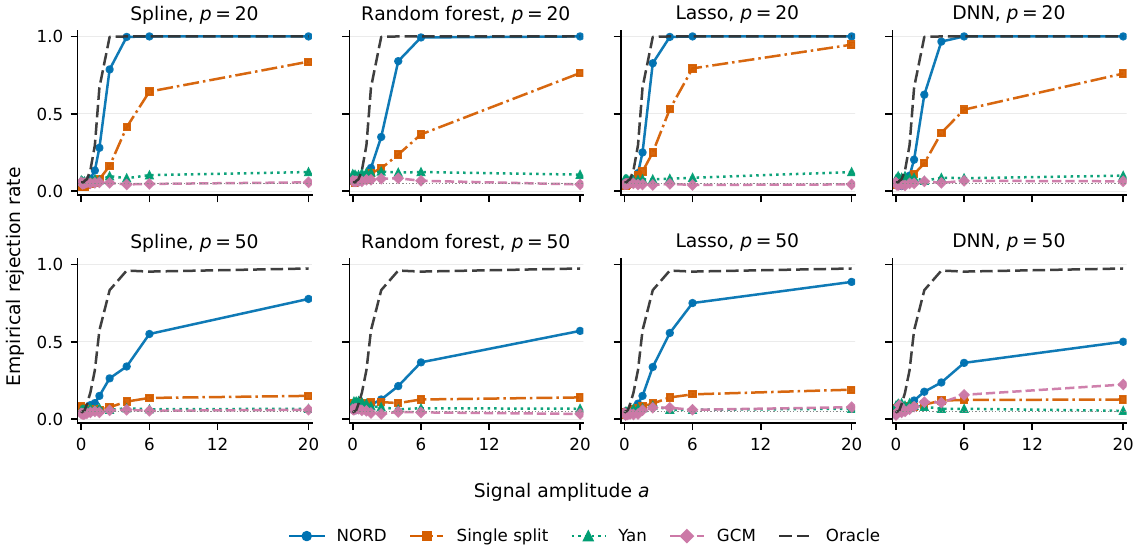}
\caption{Hierarchical alternative defined in Section~\ref{supp-app:simulation_design}: NORD, single-split, Yan, {GCM} and oracle rejection rates by outcome learner and dimension.}
\label{fig:simulation_neural}
\end{figure}

Supplementary Figure~\ref{supp-fig:simulation_size} summarizes empirical size across
the $32$ null simulation configurations. The upper tails include some elevated null
rejection rates. In the hierarchical design, the forest-based Yan test
at $p=20$ and single-split test at $p=50$ have rates $0.110$ and $0.097$,
respectively, compared with the nominal level $0.05$.
PCM does not maintain nominal size in these random-forest
experiments. Supplementary Section~\ref{supp-app:pcm_comparison} reports
these comparisons and discusses residualization bias as a possible
explanation.
For power, Figure~\ref{fig:simulation_neural} compares NORD, single-split, Yan,
GCM and oracle tests across all four outcome learners for the
hierarchical design. NORD has higher power than the single-split,
Yan and GCM tests and is closer to the oracle.
Single splitting uses the same orthogonalization but only half the
observations for testing. Supplementary
Figures~\ref{supp-fig:simulation_additive}--\ref{supp-fig:simulation_composition}
give the corresponding random-forest comparisons for the other three
designs and also include PCM. GCM generally has less power than NORD
and is most competitive for pairwise products.

{With an interpolating nearest-neighbor outcome fit and known
propensity, NORD returns $p=1$ under the null and alternatives
($n=400$, $500$ replications); five-fold CF-NORD avoids this failure
(Supplementary Section~\ref{supp-app:crossfit_stress}).
Supplementary Section~\ref{supp-app:crossfit_small_sample} compares
NORD with two-fold CF-NORD using additive cubic splines at
$n=120,160$. Both procedures test all observations, but CF-NORD
halves the nuisance training sample. Across two additive response
models and $a\in\{2,2.5,3.2\}$, NORD has higher observed power in all
$12$ settings.}

\Needspace{2\baselineskip}
\subsection{Conditional average treatment effects}
\label{sec:simulation_cate}

We examine the CATE application in Section~\ref{sec:cate_application}
using the hierarchical design with $n=400$ and $p=20$, retaining the
same signal, amplitude grid, and nuisance learners. The treatment-arm
noise standard deviations are now $1$ and $1.5$. The CATE is
$\tau_{\mathrm C}(X)=af_{\mathrm N}(X)$, while the population average
treatment effect is zero at every amplitude, so the experiment assesses
detection of heterogeneous effects whose average is zero; at $a=0$, the
conditional means agree despite unequal conditional variances.
Supplementary Section~\ref{supp-app:simulation_cate} gives the setup.

\begin{figure}[htbp]
\centering
\includegraphics[width=0.80\linewidth,trim=0 4bp 0 1bp,clip]{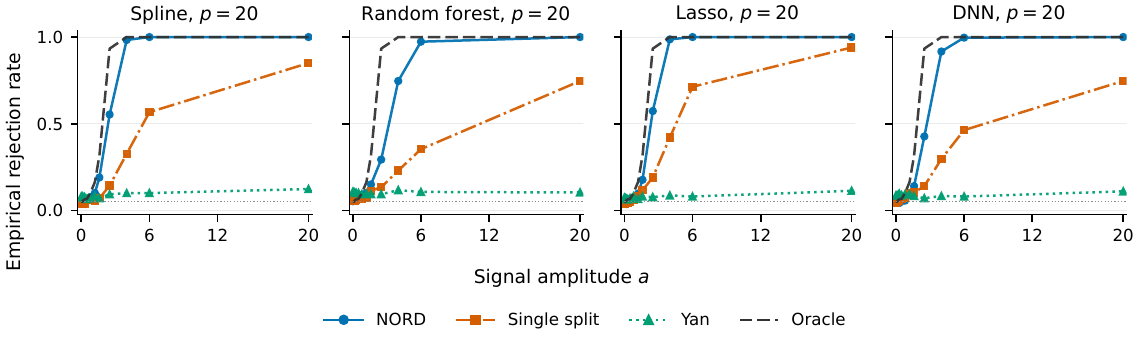}
\caption{{CATE experiment: rejection rates by outcome learner, with
$300$ replications and nominal level $0.05$. }}
\label{fig:simulation_cate}
\end{figure}

Figure~\ref{fig:simulation_cate} compares NORD, single splitting, the method of \citet{yan2025machine}, and an oracle test across four outcome learners. NORD maintains the nominal level for every learner and has substantially higher power than single splitting, whereas the method of \citet{yan2025machine} over-rejects under the null.

\FloatBarrier
\subsection{Conditional local average treatment effects}
\label{sec:simulation_late}

We also examine conditional LATE testing with a binary instrument,
endogenous treatment, and $60\%$ compliers. The complier effect is
$\tau_{\mathrm L}(X)=af_{\mathrm N}(X)$, while noncompliers have mean
treatment effect $1$, so the LATE null holds at $a=0$ although the
population average treatment effect is $0.4$. We retain $n=400$, $p=20$,
the amplitude grid, and the four tests and learners from the CATE
experiment. NORD uses the instrument as its population indicator
without fitting the first stage or the LATE.
Supplementary Section~\ref{supp-app:simulation_late} gives the construction
and implementation.

\begin{figure}[htbp]
\centering
\includegraphics[width=0.80\linewidth,trim=0 4bp 0 1bp,clip]{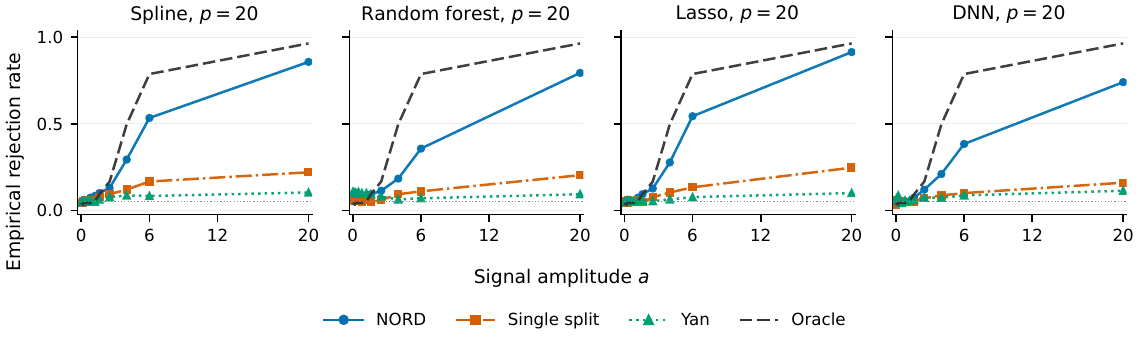}
\caption{{LATE experiment: rejection rates by outcome learner,
with $300$ replications and nominal level $0.05$. The first stage is
$0.6$.}}
\label{fig:simulation_late}
\end{figure}

Figure~\ref{fig:simulation_late} shows that NORD detects complier effect
heterogeneity while remaining close to the nominal level, with mild
over-rejection only when the outcome regression is fitted by random
forests. Supplementary
Tables~\ref{supp-tab:simulation_cate_size}--\ref{supp-tab:simulation_late_size}
report all null rejection rates. 
\FloatBarrier

\section{Integrative Potential and Satisfaction}
\label{sec:real_data}

{We apply NORD and CF-NORD to the CaSiNo corpus of campsite
negotiations \citep{chawla-etal-2021-casino}. Two participants negotiate
over food, water and firewood after receiving resource rankings.
Aligned rankings make them compete for the same valuable items;
different rankings can create opportunities for mutually beneficial
exchange. We test whether conditional mean-satisfaction regressions agree
across these environments.}

\subsection{Negotiation design, outcome and covariates}
\label{sec:casino_design}
\label{sec:casino_test}

{CaSiNo contains $1{,}030$ dialogues involving $846$ participants.
After the pre-survey, participants receive random permutations of
priorities worth $5$, $4$ and $3$ points per item and are randomly paired.
With three items of each resource, the maximum joint score is
$M_i=3\sum_{j=1}^3\max\{v_{i1j},v_{i2j}\}$, where $v_{irj}$ is
participant $r$'s value for resource $j$. We compare aligned rankings
($M_i=36$, $D_i=0$) with maximal integrative potential
($M_i=42$, $D_i=1$), excluding the intermediate regime.}

{Among $652$ eligible dialogues, we retain a dialogue only if neither
participant has appeared in a previously retained dialogue. This gives
$232$ dialogues: $73$ aligned and $159$ maximal-potential negotiations.
For satisfaction ratings $S_{ir}\in\{1,\ldots,5\}$, the outcome is
$Y_i^{\mathrm{mean}}=(S_{i1}+S_{i2})/2$.
The analysis of whether both participants are maximally satisfied is reported in Supplementary Figure~\ref{supp-fig:casino_max_comparisons} and Section~\ref{supp-app:casino_full}.}

{The $36$ baseline coordinates summarize age, gender, ethnicity,
education, social value orientation and Big Five personality traits,
using only the pre-survey and a representation invariant to participant
order. We analyze these alone and with $128$ coordinates from signed feature hashing
for word unigrams and bigrams in the first six natural chat turns,
three per participant, before any platform action
\citep{weinberger2009feature}. The text vector has unit norm; assigned
rankings, prepared arguments, allocations, scores, later dialogue and
satisfaction ratings are excluded. Thus the second analysis retains all
baseline information and adds opening language. Supplementary
Section~\ref{supp-app:casino_covariates} gives the full covariate construction,
and Section~\ref{supp-app:casino_full} reports the complete comparisons.}

\Needspace{2\baselineskip}
\subsection{Regression-equality comparisons}
\label{sec:casino_results}

{For each covariate set, we test conditional-mean equality
across regimes.
Both nuisance regressions use the same covariates, with ridge, Lasso
and random-forest learners, $5{,}000$ centered Gaussian multipliers and
a Gaussian kernel with bandwidth $h=1$; CF-NORD uses $K=5$.
The kernel uses fixed baseline scales and the unit-norm text vector.}

{Figure~\ref{fig:casino_comparisons} reports the mean-satisfaction comparisons.
Every learner and procedure rejects at $h=1$: mean-satisfaction
$p$-values are at most $12/5001$.
Ridge regression gives no rejection at $h=0.5$ and $p=1/5001$ throughout
at $h=2$, demonstrating sensitivity to kernel scale.
We report the same bandwidths for every comparison, without selecting
one by its resulting $p$-value.}

\begingroup
\begin{figure}[htbp]

\centering
\footnotesize
\setlength{\abovecaptionskip}{5pt}
\setlength{\belowcaptionskip}{0pt}
\textbf{(i) Baseline: mean satisfaction}\par
\includegraphics[width=0.82\linewidth,trim=0 30bp 0 0,clip]{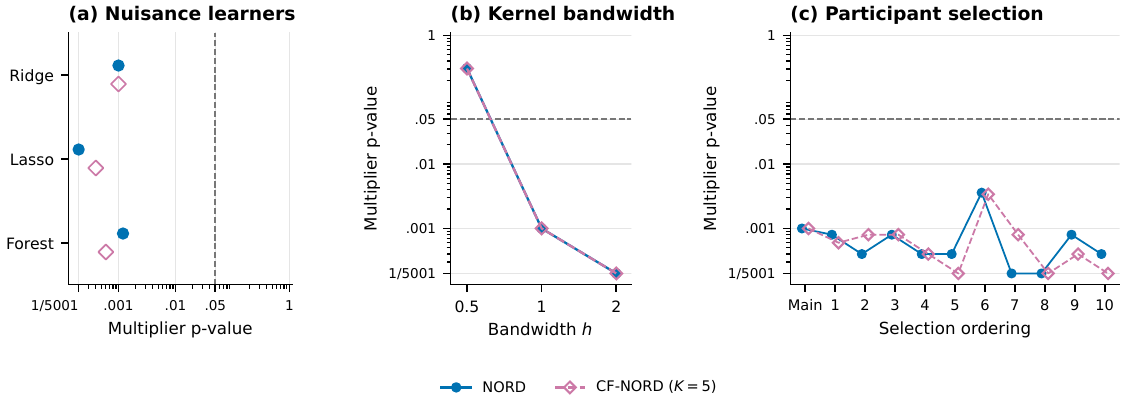}\par
\textbf{(ii) Baseline and opening language: mean satisfaction}\par
\includegraphics[width=0.82\linewidth,trim=0 30bp 0 13bp,clip]{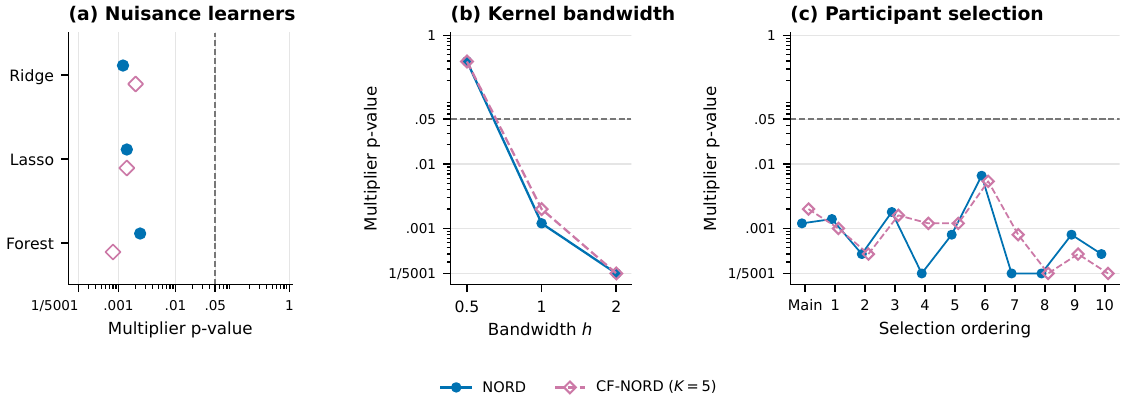}\par
\includegraphics[width=0.82\linewidth,trim=0 5bp 0 180bp,clip]{figures/casino_baseline_cate.pdf}\par
\caption{{CaSiNo mean-satisfaction comparisons using baseline covariates alone (i) or with opening language (ii): (a) nuisance learners at $h=1$,
(b) ridge bandwidth sensitivity and (c) ten alternative participant
selections at $h=1$. The reference sample has $n=232$; CF-NORD uses
$K=5$, with $5{,}000$ multipliers. Gray dashed lines mark $0.05$.}}
\label{fig:casino_comparisons}
\end{figure}

\subsection{Sensitivity to participant selection}
\label{sec:casino_selection}

{Ten alternative participant-removal orderings, none selected by its
test result, yield mean-satisfaction $p$-values at most $33/5001$.
Each alternative shares $135$--$147$ dialogues with the reference
selection. These overlapping selections assess sensitivity to
participant removal and are not independent replications.
Participant removal neither establishes independent sampling nor
undoes corpus filtering, so the comparisons remain exploratory.}

{Under consistency, conditional ignorability and overlap, baseline
contrasts admit the CATE interpretation in Section~\ref{sec:cate_application},
averaging over ranking configurations within each regime. Original
random assignment motivates these assumptions but does not verify
them in the selected sample. Rejection permits a constant nonzero
effect and does not establish treatment-effect heterogeneity.
Opening language is recorded after ranking assignment and may respond
to it. Conditioning on language therefore changes the null and yields
a conditional association; differences in $p$-values do not identify
a causal contribution of language.}

{Supplementary Figure~\ref{supp-fig:real_data_casino_words} compares marginal
opening-word frequencies using Jeffreys-smoothed log odds, counting
each word once per dialogue. We select six words associated with each group by
absolute standardized contrast. Terms including \emph{excited},
\emph{yes} and \emph{forward} occur more often in maximal-potential
negotiations, whereas \emph{sorry}, \emph{kids} and \emph{children}
favor aligned rankings. The pointwise $95\%$ dialogue-bootstrap
intervals do not adjust for word selection or multiple comparisons.
These descriptive contrasts identify neither individual words'
contributions to the RKHS discrepancy nor causal effects of language
on satisfaction.}

\endgroup

\section{Discussion}
\label{sec:discussion}

NORD tests equality of regression functions by combining an orthogonal residual-product moment with an RKHS discrepancy. Because the moment is orthogonal to both nuisance functions, flexible learners can be used for nuisance estimation, and our theory gives finite-sample calibration bounds, power guarantees and conditions for valid inference without sample splitting; CF-NORD offers an alternative under its own nuisance-rate conditions. The same construction yields tests of zero conditional average and local average treatment effects and of treatment effects in regression discontinuity designs under local randomization, without estimating the effect functions. Future research directions include data-dependent kernel selection, verification of the sample-reuse conditions for a broader range of learners, and settings with dependent observations.

\section*{Acknowledgments}

Paromita Dubey thanks Prof.~Panos Toulis and
Prof.~Richard Guo for discussions that helped improve preliminary
versions of the manuscript.

\section*{Data and code availability}
The CaSiNo corpus \citep{chawla-etal-2021-casino} is available through
ConvoKit at \url{https://convokit.cornell.edu/documentation/casino-corpus.html}.
Code for the simulations and application is provided at
\url{https://github.com/suntiansheng/RKHS-testing}.

\begingroup
\section*{Supplementary material}\hypertarget{supplement}{}
The supplement contains proofs, additional calibration and power results, the cross-fitted procedure, simulation details and further results for the negotiation application.

\endgroup

\end{document}